\documentclass[10pt,a4paper]{article}
\usepackage[T1]{fontenc}
\usepackage[utf8]{inputenc}
\usepackage[left=27mm,right=27mm,top=12.2mm,bottom=10.8mm,headsep=28.8pt,includehead,includefoot]{geometry}
\usepackage{mathpazo,amsmath,amsthm,graphicx,booktabs,microtype,indentfirst,fancyhdr,caption,titlesec,etoolbox,xcolor,tikz}
\definecolor{linkblue}{HTML}{0875B7}
\usepackage[numbers,sort&compress]{natbib}
\usepackage[colorlinks,allcolors=linkblue]{hyperref}
\hypersetup{pdftitle={Assembly Theory and the Limits of Compression Measures},pdfauthor={Szymon Tworz and Wawrzyniec Bieniawski}}
\IfFileExists{orcidlink.sty}{\usepackage{orcidlink}}{\newcommand{\orcidlink}[1]{}}
\newcommand{\orcid}[1]{\scalebox{1.32}{\orcidlink{#1}}}

\AtBeginDocument{\setlength{\abovedisplayskip}{11.7pt}\setlength{\belowdisplayskip}{11.7pt}}
\titleformat{\section}{\raggedright\fontsize{12}{12}\selectfont\bfseries}{\thesection.}{.33em}{}
\titlespacing*{\section}{0pt}{12pt}{3pt}
\AtBeginEnvironment{table}{\linespread{1}}
\newtheoremstyle{spaced}{12pt}{12pt}{\itshape}{}{\bfseries}{.}{.5em}{}
\theoremstyle{spaced}
\newtheorem{Theorem}{Theorem}
\newtheorem{Lemma}{Lemma}

\newcommand{\backnote}[2]{\par\vspace{6pt}\noindent{\fontsize{9}{11.2}\selectfont\textbf{#1:} #2\par}}

\makeatletter
\renewcommand{\NAT@bibsetnum}[1]{\labelwidth=17.2pt \labelsep=1.5mm \leftmargin=21.5pt \topsep=0pt \parsep=0pt \itemsep=0pt}
\AtBeginDocument{\let\NAT@space\relax}
\makeatother

\begin{document}
\thispagestyle{empty}

\vspace*{-16pt}
\noindent\textit{Article}\par
{\noindent\raggedright\fontsize{18}{18}\selectfont\bfseries Assembly Theory and the Limits\\ of Compression Measures\par}
\vspace{12pt}
\noindent\textbf{Szymon Tworz \orcid{0009-0002-7010-3534} and Wawrzyniec Bieniawski \orcid{0009-0000-9943-886X}}\par
\vspace{23.5pt}
{\noindent\fontsize{8}{8}\selectfont Dom Zatorski Scientific Foundation, Chorzów, Poland\par}

\vspace{12.8pt}
\noindent\textbf{Abstract}\par
\vspace{6pt}
\noindent
Two length-twelve binary words share all repeats, their counts and maximum disjoint counts.
Five compression measures (LZ76, LZ77, LZW, Re-Pair and Sequitur) agree in both reading directions, yet the assembly indices (ASIs) are seven and eight.
Over growing alphabets the additive gap can grow linearly with word length.
All five measures reverse the ASI ranking for a second pair.
At length fifteen the reversal survives all Re-Pair digram ties and both LZ77 overlap conventions.
Across 28,000 tRNA shuffles, the Spearman correlation of ASI with LZW is $0.863$ when pooled, but its mean within source sequences stays below $0.02$ in either reading direction.

\vspace{12pt}
\noindent\textbf{Keywords:}\hspace{.75em}assembly theory; assembly index; smallest grammar problem; grammar compression; straight-line programs; repeated substrings; dictionary compression

\vspace{12pt}
\noindent\textbf{MSC:}\hspace{.5em}68R15; 68P30

\vspace{15.5pt}\hrule\vspace{12.5pt}

\section{Introduction}

Let $a(w)$ denote the assembly index (ASI) of a nonempty word \cite{sharma_assembly_2023,bieniawski_assembly_2026}.
Letters are free.
Each step joins two available words, and every result remains available.
Equivalently, $a(w)$ is the smallest number of binary concatenation rules in a straight-line program for $w$ \cite{masierak_computational_2026}.
This is a form of the smallest grammar problem \cite{charikar_smallest_2005}, with size counted in binary rules.

Computing $a(w)$ is NP-hard over general (unbounded) alphabets \cite{masierak_computational_2026}.
The summaries considered here are computable in polynomial time, so a polynomial-time recovery procedure would imply $\mathrm{P}=\mathrm{NP}$.
Charikar et al.~\cite{charikar_smallest_2005} showed that the ratio of minimum grammar size to LZ77 phrase count can grow without bound.
We ask a different question.
Can \emph{any} function of the repeat inventory and all five measures in Table~\ref{tab1} recover $a(w)$?

Ozelim et al.~\cite{ozelim_assembly_2026} suggest that LZW and the index can be derived from each other ``except for small local variations that vanish rapidly as a function of length''.
This suggestion arose from numerical experiments.
We test its uniform interpretation.
Sections~\ref{sec3} and~\ref{sec4} give families over growing alphabets for which the ASI gap grows linearly with length.
Kempes et al.~\cite{kempes_assembly_2025} compare ASI with Shannon entropy, Huffman coding and LZW separately.
Our first pair tests the five measures jointly.
These examples are compatible with close empirical agreement on many strings \cite{bieniawski_assembly_2026_1}.
Section~\ref{sec6} asks how much of such agreement survives once length and trinucleotide counts are fixed.

Our inventory records each letter and each repeated substring by name.
It counts all occurrences and, separately, the largest set of disjoint occurrences.
It omits positions.

\section{A Binary Counterexample}\label{sec2}

\begin{figure}[ht!]
\centering
\resizebox{.84\linewidth}{!}{%
\begin{tikzpicture}[x=24pt,y=21pt]
\foreach \i in {1,...,12} \node[font=\footnotesize] at (\i,.85) {\i};
\foreach \a/\b/\c/\d in {1/3/0/12,4/6/0/12,7/9/0/26,10/12/0/26,3/4/-1/12,6/8/-1/26,10/12/-1/26}
\draw[fill=black!\d,thin] (\a-.44,\c-.40) rectangle (\b+.44,\c+.40);
\foreach \v [count=\i] in {A,A,B,A,A,B,B,B,A,B,B,A} \node at (\i,0) {\v};
\foreach \v [count=\i] in {A,A,B,A,B,B,B,A,A,B,B,A} \node at (\i,-1) {\v};
\node at (0,0) {$x$}; \node at (0,-1) {$y$};
\node at (14,0) {$a(x)=7$};\node at (14,-1) {$a(y)=8$};
\node at (3,-2) {\small $x:\ \mathrm{AB}\to\mathrm{AAB},\quad\mathrm{BB}\to\mathrm{BBA}$};
\node at (10.4,-2) {\small $y:\ \mathrm{BA}\to\mathrm{BBA}$, with $\mathrm{BA}$ also used alone};
\end{tikzpicture}}
\caption{Optimal segmentations.
In $x$, four rules and three joins cost seven.
In $y$, the second AAB overlaps both copies of BBA.
Two rules and six joins cost eight.
Unboxed letters are individual tokens.}\label{fig1}
\end{figure}
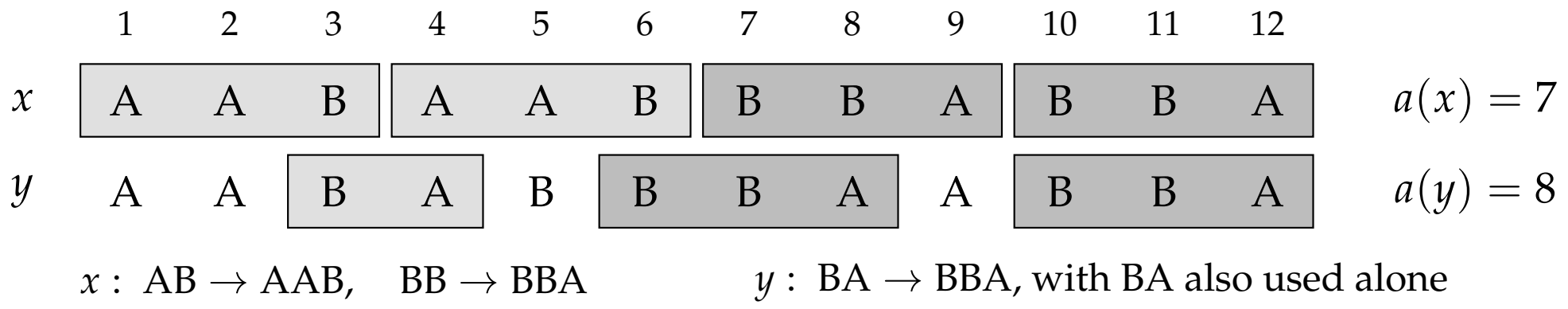

Consider the words
\begin{equation}
x=\mathrm{AABAABBBABBA},\qquad y=\mathrm{AABABBBAABBA}.
\end{equation}
Figure~\ref{fig1} shows an optimal segmentation of each.

Both words contain six A's and six B's.
Here is their entire inventory beyond single letters, with total and disjoint counts in that order.
\[
\mathrm{AA}\,(2,2)\quad\mathrm{AB}\,(3,3)\quad\mathrm{BA}\,(3,3)\quad\mathrm{BB}\,(3,2)\quad
\mathrm{AAB}\,(2,2)\quad\mathrm{ABB}\,(2,2)\quad\mathrm{BBA}\,(2,2)
\]
The singleton triples ABA, BAA, BAB and BBB also coincide.
No length-four substring repeats.
All substring count histograms therefore agree, even at lengths where the singleton words differ.
The inventory is impeccable.
It has simply neglected to say where anything is.

Table~\ref{tab1} lists five measures in both reading directions.
They are the LZ76 phrase count \cite{lempel_complexity_1976} as computed by Kaspar and Schuster \cite{kaspar_easily_1987}, the LZ77 phrase count \cite{ziv_universal_1977}, the LZW code count \cite{welch_technique_1984}, and the sizes of the Re-Pair \cite{larsson_off-line_2000} and Sequitur \cite{nevill-manning_identifying_1997} grammars.
Phrases and codes are not joins, so LZ counts can fall below ASI, while grammar sizes, here and in \cite{bieniawski_assembly_2026_1}, cannot.
LZ77 here lets a phrase overlap its source.
Section~\ref{sec3} states the remaining conventions.
Re-Pair costs 8 for both words under every choice of ties.

\begin{table}[ht!]
\caption{Compression measures of both words.
LZ columns count phrases or codes, grammar columns count binary joins.}\label{tab1}
\centering\small
\begin{tabular*}{\linewidth}{@{\extracolsep{\fill}}lcccccc@{}}
\toprule
\textbf{Direction} & \textbf{LZ76} & \textbf{LZ77} & \textbf{LZW} & \textbf{Re-Pair} & \textbf{Sequitur} & \textbf{ASI} \\
\midrule
Forward, $x$ and $y$ & 5 & 7 & 8 & 8 & 8 & 7 vs.\ 8 \\
Reverse, $x$ and $y$ & 6 & 7 & 8 & 8 & 8 & 7 vs.\ 8 \\
\bottomrule
\end{tabular*}
\end{table}

\begin{Theorem}\label{thm1}
For the words in Figure~\ref{fig1}, $a(x)=7$ and $a(y)=8$.
\end{Theorem}

\begin{proof}
Expand an optimal program into a binary tree.
All nodes spelling the same word can share one rule.
Their occurrences are disjoint, since a proper descendant is shorter.
Collapse the maximal repeated internal nodes into tokens.
All internal descendants of a repeated node repeat as well.
If the dictionary has $d$ distinct repeated blocks and the resulting list has $m$ tokens, the cost is $d + m - 1$.
Conversely, a buildable dictionary and a segmentation give a program of at most that cost.

Here every shared block has length two or three.
Let $t$ be the number of shared triple types, $p$ the number of exposed pair tokens, and $b$ the number of distinct pair rules, including those used inside triples.
Each shared triple has two copies.
Counting tokens gives
\begin{equation}
a=11-3t-p+b,\qquad 2t+p\leq 3b.
\end{equation}
Indeed, each copy of a triple contains one pair node.
No pair has more than three disjoint copies.
For example, the segmentation of $y$ in Figure~\ref{fig1} has $t = 1$, $p = 1$ and $b = 1$.
We consider three cases.

\textit{No shared triple.}
At most six pair tokens fit.
To save four steps we need $p - b \geq 4$, forcing $p = 6$ and $b = 2$.
Only AB and BA can occur three times each.
A full tiling would start with AA.
Thus both words cost at least eight in this case.

\textit{One shared triple.}
Six letters remain, so $p \leq 3$.
A cost below eight requires $p > b$, which together with $2 + p \leq 3b$ forces $p = 3$ and $b = 2$.
In $y$ this is impossible, as Figure~\ref{fig2} shows.
For either word the cost is at least seven.

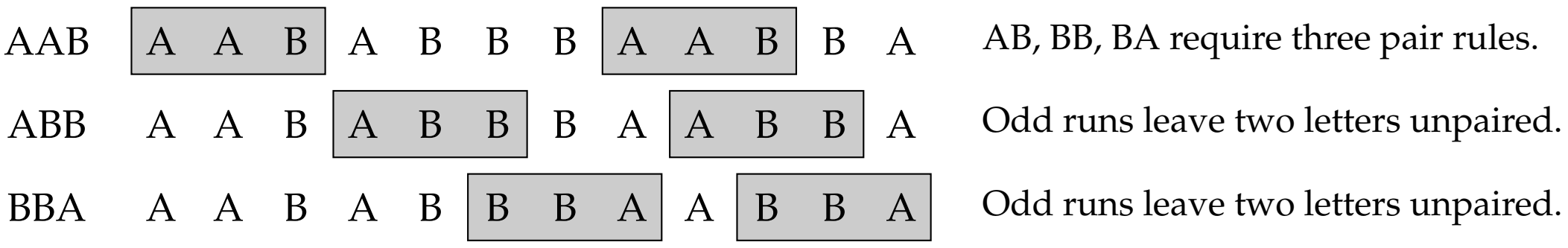
\begin{figure}[ht!]
\centering
\begin{tikzpicture}[x=17pt,y=21pt]
\foreach \s/\a/\b/\j in {AAB/1/8/2,ABB/4/9/1,BBA/6/10/0}{
\node at (-.7,\j) {\s};
\foreach \i in {\a,\b} \draw[fill=black!20,thin] (\i-.44,\j-.4) rectangle (\i+2.44,\j+.4);
\foreach \v [count=\i] in {A,A,B,A,B,B,B,A,A,B,B,A} \node at (\i,\j) {\v};}
\node[anchor=west,font=\small] at (13,2) {AB, BB, BA require three pair rules.};
\foreach \j in {0,1} \node[anchor=west,font=\small] at (13,\j) {Odd runs leave two letters unpaired.};
\end{tikzpicture}
\caption{Each row reserves both occurrences of one triple in $y$ (grey).
The remaining letters cannot be tiled by three pairs drawn from only two pair types.}\label{fig2}
\end{figure}

\textit{Two shared triples.}
The only possible tiling is AAB AAB BBA BBA in $x$.
Indeed, in $x$ the two ABB copies conflict with both other choices, and in $y$ every choice conflicts with each of the others.
AAB requires AA or AB, while BBA requires BB or BA.
Thus the tiling costs at least four dictionary entries and three joins.
More triples cannot fit.
Figure~\ref{fig1} attains both bounds and completes the proof.
\end{proof}

\section{Same Measures, Arbitrarily Many Answers}\label{sec3}

\begin{Theorem}\label{thm2}
For every positive integer $r$ there are words of length $14r$ over $4r$ distinct letters that agree in inventory and, in each reading direction, in all five measures, yet realise every ASI from $10r-1$ to $11r-1$.
\end{Theorem}

\begin{proof}
In each of $r$ slots choose $x$ or $y$ over a private pair of letters and flank it with two fresh, distinct markers.
No repeated block crosses a marker.
The dictionary argument above makes costs additive, with two extra joins per slot and one per boundary.
With $j$ copies of $y$ the cost is $7(r-j)+8j+2r+(r-1)=10r-1+j$.
The markers isolate the parsers as well.
The inventory is fixed across all choices, since every repeated word lies inside one slot.
It remains to check the measures.

Use the Kaspar--Schuster LZ76 count, greedy overlapping LZ77 with one token per longest previous match or literal, and LZW code count with a single-letter initial dictionary and no resets.
A fresh leading marker forms a phrase of its own.
In LZ76 the trailing marker finishes the last phrase, preventing a match from extending into the next slot.
In LZ77 and LZW each marker stands alone.
Thus each slot contributes $(6, 9, 10)$ forward and $(7, 9, 10)$ backward.

Re-Pair uses disjoint frequencies and leftmost ties.
The tie rule is that of Re-Pair FIFO in \cite{bieniawski_assembly_2026_1}.
Re-Pair T-NDR, introduced there, needs no such rule: it searches over all ties and keeps the smallest grammar found.
Both count AAA as two copies of AA, whereas here it counts as one.
We always replace occurrences from left to right, even when varying the choice of digram.
Our Sequitur implementation restores digram uniqueness and rule utility after each symbol.
We charge a right-hand side of length $k$ with $k - 1$ joins.
No digram containing a marker repeats.
Independent alphabets prevent shared rules across slots, and substitutions elsewhere preserve local tie order.
Each grammar therefore costs $11r - 1$ in either direction.
This proves Theorem~\ref{thm2} for the stated implementations.
\end{proof}

For a fixed $r$, let $\widehat a$ be any estimate based only on the common inventory and measures.
The two endpoints are $r$ steps apart, so the estimate misses at least one of them by $r/2$ or more.
With $n=14r$,
\begin{equation}
\max_{w\ \mathrm{in\ the\ family}}\frac{|\widehat a-a(w)|}{n}\ \geq\ \frac{r}{2n}=\frac{1}{28}.
\end{equation}
Thus the worst-case error per letter need not vanish.
This bound concerns error divided by length.
The ratio of the two indices, $(11r-1)/(10r-1)$, tends to $1.1$.
The construction uses a growing alphabet and leaves the fixed-alphabet question open.

\section{Unanimous Rank Reversal}\label{sec4}

A tie leaves open a natural objection.
Perhaps the measures preserve the order of the minima whenever they agree strictly.
Consider two further words, each with eight A's and four B's,
\begin{equation}
u=\mathrm{AABAAABBAABA},\qquad v=\mathrm{AABAABABABAA}.
\end{equation}
For this pair we fix length and composition only.
Write $w^R$ for the letters of $w$ in reverse order.

\begin{Lemma}\label{lem1}
For every nonempty word $w$, $a(w^R)=a(w)$.
\end{Lemma}

\begin{proof}
Replace each step $z=st$ in an optimal program for $w$ by $z^R=t^Rs^R$.
The operands are available at the same steps as before, so $a(w^R)\leq a(w)$.
Applying the same argument to $w^R$ gives the opposite inequality.
\end{proof}

\begin{table}[ht!]
\caption{Unanimous rank reversal.
Every measure in the five middle columns is higher for $u$ than for $v$ in each reading direction.
Re-Pair breaks ties to the left.
The last column gives the minimum.}\label{rank}
\centering\small
\begin{tabular*}{\linewidth}{@{\extracolsep{\fill}}lcccccc@{}}
\toprule
\textbf{Word} & \textbf{LZ76} & \textbf{LZ77} & \textbf{LZW} & \textbf{Re-Pair} & \textbf{Sequitur} & \textbf{ASI}\\
\midrule
$u$ & 5 & 7 & 8 & 8 & 8 & \textbf{6}\\
$v$ & 4 & 6 & 7 & 7 & 7 & \textbf{7}\\
\midrule
$u^R$ & 6 & 6 & 7 & 8 & 8 & \textbf{6}\\
$v^R$ & 4 & 5 & 6 & 7 & 7 & \textbf{7}\\
\bottomrule
\end{tabular*}
\end{table}

The saving in $u$ is easy to see.
Build AB, AAB and AABA in three steps, then join the four blocks in the first line below.
For $v$, build BA and BAA and join the six blocks in the second line.
\begin{equation}
\begin{aligned}
u&=\mathrm{AABA}\mid\mathrm{AAB}\mid\mathrm{B}\mid\mathrm{AABA},\\
v&=\mathrm{A}\mid\mathrm{A}\mid\mathrm{BAA}\mid\mathrm{BA}\mid\mathrm{BA}\mid\mathrm{BAA}.
\end{aligned}
\end{equation}
These constructions give upper bounds of six and seven.
To establish optimality we enumerated all 58,786 full binary bracketings of each word.
For each tree we counted distinct words at internal nodes.
Equal labels can share one rule, and every program expands to a tree, so the least count equals ASI.
Ten trees for $u$ attain six.
For $v$, none attains six or fewer and 392 attain seven.
These counts refer to trees, and different trees can encode the same program.

Let $S(w)$ collect the five measures for $w$ followed by the five for $w^R$.
Table~\ref{rank} gives
\[
S_i(u)>S_i(v)\quad (1\leq i\leq 10),\qquad a(u)=6<7=a(v).
\]
Every coordinatewise nondecreasing function $F$ therefore satisfies $F(S(u))\geq F(S(v))$.
Even a tie fails to reproduce the strict ASI order.

Among binary pairs of equal length and composition, no shorter pair reverses all ten comparisons, and at length twelve the pair is unique up to simultaneous reversal and simultaneous exchange of the two letters.
The property depends on the conventions, however.
With another choice among equally frequent digrams, Re-Pair reaches the minimum of six for $u$.
LZ78 \cite{ziv_compression_1978} read forward and LZ77 without self-overlap read backward both give 6 for $u$ and 7 for $v$, the same order as ASI.
The words
\begin{equation}
u'=\mathrm{ABBAAABAAAAAABA},\qquad v'=\mathrm{ABABABAABAAAAAA}
\end{equation}
avoid this.
Each has eleven A's and four B's.
In Table~\ref{robust} every measure is higher for $u'$ in both directions, except that LZ78 read backward ties.
Every strict comparison favours the opposite order to ASI.

\begin{table}[ht!]
\caption{Compression measures of $u'$ and $v'$, forward\,/\,backward.
LZ77 is counted with and without self-overlap.
LZ78 counts phrases, the last one even if incomplete.
The Re-Pair values hold for every choice of ties.}\label{robust}
\centering\small
\begin{tabular*}{\linewidth}{@{\extracolsep{\fill}}lcccccccc@{}}
\toprule
 & & \multicolumn{2}{c}{\textbf{LZ77}} & & & & & \\
\cmidrule(lr){3-4}
\textbf{Word} & \textbf{LZ76} & \textbf{overlap} & \textbf{no overlap} & \textbf{LZ78} & \textbf{LZW} & \textbf{Re-Pair} & \textbf{Sequitur} & \textbf{ASI}\\
\midrule
$u'$ & 6\,/\,6 & 7\,/\,7 & 8\,/\,9 & 8\,/\,7 & 9\,/\,9 & 10\,/\,10 & 10\,/\,10 & \textbf{8}\\
$v'$ & 5\,/\,4 & 5\,/\,5 & 7\,/\,8 & 7\,/\,7 & 8\,/\,8 & 9\,/\,9 & 9\,/\,9 & \textbf{9}\\
\bottomrule
\end{tabular*}
\end{table}

For $u'$, build AB and AA, join AA to AB to obtain AAAB, then append A.
These four steps give the reusable blocks in the first line.
Four more joins finish $u'$.
For $v'$, build AB and AA and join the eight blocks in the second line.
\begin{equation}
\begin{aligned}
u'&=\mathrm{AB}\mid\mathrm{B}\mid\mathrm{AAABA}\mid\mathrm{AA}\mid\mathrm{AAABA},\\
v'&=\mathrm{AB}\mid\mathrm{AB}\mid\mathrm{AB}\mid\mathrm{A}\mid\mathrm{AB}\mid\mathrm{AA}\mid\mathrm{AA}\mid\mathrm{AA}.
\end{aligned}
\end{equation}
We enumerated all 2,674,440 bracketings of each word.
Only 28 attain eight for $u'$, 4,458 attain nine for $v'$, and none does better.
No shorter binary pair of equal length and composition reverses the five original measures in both directions for every choice among tied Re-Pair digrams while also reversing non-overlapping LZ77 in both directions.

The reversal also grows with length.
With markers as in Theorem~\ref{thm2}, $r$ copies of $u'$ or $v'$ over separate alphabets have length $17r$.
For LZ78 a fresh trailing marker completes any unfinished phrase or forms a phrase of its own.
No entry containing it can recur.
The other parsers are isolated as before.
For the copies of $u'$, ASI is $11r-1$ while Re-Pair and Sequitur cost $13r-1$.
For the copies of $v'$, all three equal $12r-1$.
Each LZ count is higher by at least $r$ for $u'$, except for backward LZ78, which ties at $9r$.
Unanimity, apparently, is no substitute for optimality.

\section{Computational Results}

\noindent\textit{Binary enumeration.}
We enumerated all 8,190 nonempty binary words through length twelve.
Under our conventions the first match of inventory and measures with different ASI occurs at length eleven using forward measures and at twelve using both directions.
We independently checked each word in Figure~\ref{fig1} against all 58,786 binary bracketings, counting distinct internal substrings.
For the additional minimality claims we searched through length fourteen, testing the conditions on the measures before computing minima for candidate pairs.
Exchanging A and B preserves the measures and ASI, so one of each pair of complementary composition classes suffices.

\medskip\noindent\textit{Dependence on the LZ variant.}
The match of $x$ and $y$ depends on the LZ77 variant.
If a phrase may not overlap its source, as in \cite{charikar_smallest_2005}, LZ77 gives 7 for $x$ and 8 for $y$ and tells them apart.
LZ78 does the same when the words are read backward, with 6 and 7.
With both measures added to the key, in both directions, the shortest binary pair with equal keys and different ASI has length fourteen.
Up to reversal and letter exchange, it consists of AABAABBBBABBBA with ASI 8 and AABBBBAABABBBA with ASI 9.
All statements on shortest pairs in this note rest on exhaustive enumeration.

\medskip\noindent\textit{Trinucleotide-preserving controls.}
We examined 28,000 distinct shuffles of 28 tRNA sequences (57--74 bases), with 1,000 shuffles per source.
Fourteen are mitochondrial tRNA-Ser sequences with anticodon GCU from NCBI RefSeq.
The other fourteen are tRNA-Phe sequences with anticodon GAA from GtRNAdb \cite{chan_gtrnadb_2016}, without introns and the 3$'$ CCA tail.
The tRNA-Phe sequences of zebrafish, chicken, mouse and human are identical, so the 28 sources comprise 25 distinct sequences.
The shuffles are uniformly random Eulerian walks \cite{altschul_significance_1985,jiang_ushuffle:_2008}, which preserve all trinucleotide counts and both terminal dinucleotides.
Accession numbers, loci, seeds and code are in the supplement.

All ASI values in this panel were computed with the finder KRFAST47 (gene variant, version exp-krfast47-genes-20261216).
It reports a value only when the proven lower bound equals the cost of an explicit pathway, and a separate program verified every pathway.
An independent mixed-integer model gave the same ASI for 560 of these shuffles, 20 drawn at random from each source.

Within each source we grouped words by the five forward measures and the sorted multiplicities of repeated substrings at each length.
Of 27,461 groups, 498 contained at least two words.
In 298 of these groups ($59.84\%$), ASI took more than one value, with differences of up to three steps.
Pooling the four identical sources gives 380 of 636 groups ($59.75\%$).

\begin{table}[ht!]
\caption{Three trinucleotide-preserving shuffles of the same tRNA-Phe sequence from \textit{Methanocaldococcus jannaschii}.
All five forward measures agree.
An independent mixed-integer model confirmed the three minima.}\label{tab2}
\centering\small
\begin{tabular*}{\linewidth}{@{\extracolsep{\fill}}lcccccc@{}}
\toprule
\textbf{Shuffle} & \textbf{LZ76} & \textbf{LZ77} & \textbf{LZW} & \textbf{Re-Pair} & \textbf{Sequitur} & \textbf{ASI}\\
\midrule
680 & 24 & 36 & 43 & 48 & 47 & \textbf{43} \\
706 & 24 & 36 & 43 & 48 & 47 & \textbf{44} \\
787 & 24 & 36 & 43 & 48 & 47 & \textbf{45} \\
\bottomrule
\end{tabular*}
\end{table}

\medskip\noindent\textit{Scope of the comparison.}
The three words in Table~\ref{tab2} each have six repeated substrings of length four and one of length five, each occurring twice.
No longer substring repeats.
The shuffles of a source share all named counts up to length three.
Longer repeats need to match only in their sorted multiplicities, and disjoint counts need not match at all.
With the backward measures added to the key, no two shuffles of a source agree.
Grouping within each source by the full named inventory of Section~\ref{sec2} instead, without the measures, gives 460 groups of two or more words in total, and ASI varies in 272 of them ($59.13\%$).
Only one pair of shuffles matches in both the inventory and the five forward measures, and its two ASI values are equal.
The fractions above weight each group equally, regardless of size.
They describe synthetic controls and do not estimate biological prevalence or the probability of disagreement for a random pair.

\section{How Much Does Pooling Matter?}\label{sec6}

We computed Spearman correlations between ASI and each forward measure, assigning average ranks to ties.
For binary words we compared the complete enumeration with the 4,096 words of length twelve.
For the tRNA shuffles we used three comparisons.
First we ranked all 28,000 shuffles together.
Next we ranked within each length, centred the ranks within that length and correlated the pooled residuals.
Finally we calculated a separate $\rho$ for each source sequence and averaged the 28 coefficients with equal weights.

\begin{table}[ht!]
\caption{Rank correlations with ASI.
The final column tests the mean within-source correlation using two-sided permutations with Bonferroni adjustment for five measures.}\label{cor}
\centering\small
\begin{tabular*}{\linewidth}{@{\extracolsep{\fill}}lrrrrrr@{}}
\toprule
&\multicolumn{2}{c}{\textbf{Binary words}}&\multicolumn{3}{c}{\textbf{tRNA shuffles}}&\\
\cmidrule(lr){2-3}\cmidrule(lr){4-6}
\textbf{Measure}& $n=1$--$12$ & $n=12$ & Pooled & By length & Source mean & $p_{\rm adj}$\\
\midrule
Re-Pair & $0.920$ & $0.866$ & $0.931$ & $0.642$ & $0.4613$ & $0.0005$ \\
Sequitur & $0.884$ & $0.801$ & $0.896$ & $0.478$ & $0.3220$ & $0.0005$ \\
LZ77 & $0.534$ & $0.411$ & $0.856$ & $0.385$ & $0.2004$ & $0.0005$ \\
LZ76 & $0.371$ & $0.222$ & $0.811$ & $0.295$ & $0.1193$ & $0.0005$ \\
LZW & $0.599$ & $0.351$ & $0.863$ & $0.214$ & $-0.0007$ & $1.000$ \\
\bottomrule
\end{tabular*}
\end{table}

\begin{figure}[ht!]
\centering
\begin{tikzpicture}[x=1pt,y=1pt,font=\footnotesize]
\node[anchor=west] at (0,112) {Spearman $\rho$};
\foreach \i/\tick in {0/0.0,1/0.2,2/0.4,3/0.6,4/0.8,5/1.0}{
\draw[black!16] (30,20*\i)--(340,20*\i);
\node[left] at (30,20*\i) {\tick};
\node[below] at (30+62*\i,-1) {\the\numexpr7+\i\relax};}
\node at (185,-25) {Word length};
\definecolor{curve}{HTML}{00486A}
\draw[curve,line width=1pt,solid] plot coordinates {(30,94.234) (92,89.716) (154,93.366) (216,88.427) (278,89.368) (340,86.565)};
\foreach \p in {(30,94.234),(92,89.716),(154,93.366),(216,88.427),(278,89.368),(340,86.565)} \fill[curve] \p circle (1.7pt);
\node[anchor=west,text=curve] at (345,88.57) {Re-Pair};
\definecolor{curve}{HTML}{008577}
\draw[curve,line width=1pt,dashed] plot coordinates {(30,94.234) (92,88.146) (154,91.648) (216,85.154) (278,83.542) (340,80.060)};
\foreach \p in {(30,94.234),(92,88.146),(154,91.648),(216,85.154),(278,83.542),(340,80.060)} \fill[curve] \p circle (1.7pt);
\node[anchor=west,text=curve] at (345,78.06) {Sequitur};
\definecolor{curve}{HTML}{9B471D}
\draw[curve,line width=1pt,solid] plot coordinates {(30,37.587) (92,43.995) (154,33.796) (216,39.175) (278,37.405) (340,41.061)};
\foreach \p in {(30,37.587),(92,43.995),(154,33.796),(216,39.175),(278,37.405),(340,41.061)} \fill[curve] \p circle (1.7pt);
\node[anchor=west,text=curve] at (345,43.06) {LZ77};
\definecolor{curve}{HTML}{495262}
\draw[curve,line width=1pt,densely dotted] plot coordinates {(30,14.022) (92,13.987) (154,11.837) (216,15.228) (278,17.386) (340,22.180)};
\foreach \p in {(30,14.022),(92,13.987),(154,11.837),(216,15.228),(278,17.386),(340,22.180)} \fill[curve] \p circle (1.7pt);
\node[anchor=west,text=curve] at (345,22.18) {LZ76};
\definecolor{curve}{HTML}{863E7D}
\draw[curve,line width=1pt,dashed] plot coordinates {(30,29.393) (92,20.470) (154,26.660) (216,32.238) (278,38.560) (340,35.053)};
\foreach \p in {(30,29.393),(92,20.470),(154,26.660),(216,32.238),(278,38.560),(340,35.053)} \fill[curve] \p circle (1.7pt);
\node[anchor=west,text=curve] at (345,33.05) {LZW};
\end{tikzpicture}
\caption{All $2^n$ binary words at each length $n$.
Re-Pair and Sequitur give the strongest rank correlations with ASI at every length shown.
Their points coincide at $n=7$.
Up to length six both equal ASI for every word.}\label{lengths}
\end{figure}
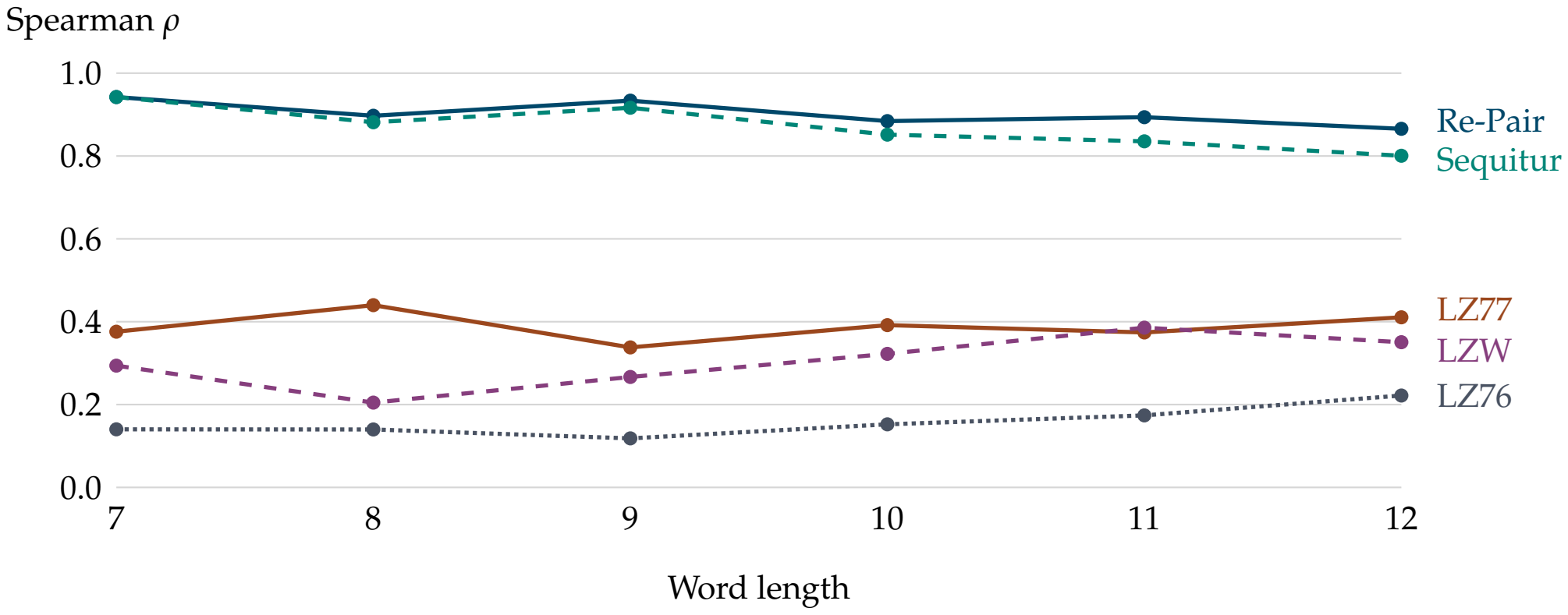

For binary words of length twelve, Re-Pair retains a correlation of $0.866$, whereas LZW falls from $0.599$ in the pooled enumeration to $0.351$ (Figure~\ref{lengths}).
The binary coefficients describe complete finite sets.
We report no sampling tests for them.

\begin{figure}[ht!]
\centering
\begin{tikzpicture}[x=1pt,y=1pt,font=\footnotesize]
\definecolor{dotblue}{HTML}{156283}
\definecolor{rust}{HTML}{AC4216}
\foreach \x/\tick in {0/0.0,1/0.2,2/0.4,3/0.6,4/0.8,5/1.0}{
\draw[black!18] (65+66*\x,-13)--(65+66*\x,119);
\node[below] at (65+66*\x,-14) {\tick};}
\node[below] at (32,-14) {$-0.1$};
\draw[black!65] (65,-13)--(65,119);
\node at (222,-37) {Spearman $\rho$};
\fill[dotblue] (12,142) circle (1.6pt);
\node[right] at (15,142) {One source};
\fill (111,139) rectangle (117,145);
\node[right] at (120,142) {Mean across sources};
\draw[thick,rust] (266,142) circle (3pt);
\node[right] at (271,142) {Pooled};
\node[anchor=east] at (28,104) {Re-Pair};
\foreach \p in {(167.950,104.00),(172.763,104.00),(176.653,104.00),(189.484,104.00),(191.568,100.90),(194.974,104.00),(196.632,100.90),%
(198.729,104.00),(200.043,100.90),(202.979,104.00),(204.146,100.90),(205.039,107.10),(209.777,104.00),(209.808,100.90),%
(213.238,104.00),(214.017,100.90),(215.564,107.10),(215.956,97.80),(223.288,104.00),(224.200,100.90),(229.924,104.00),%
(237.551,104.00),(240.633,104.00),(252.554,104.00),(258.577,104.00),(261.543,100.90),(286.682,104.00),(288.175,100.90)} \fill[dotblue] \p circle (1.35pt);
\draw[white,fill=black,line width=.6pt] (214.230,101) rectangle (220.230,107);
\draw[rust,line width=1.2pt] (372.38,104) circle (3pt);
\node[anchor=east] at (28,78) {Sequitur};
\foreach \p in {(150.617,78.00),(152.081,74.90),(153.184,81.10),(154.015,78.00),(158.266,78.00),(158.351,74.90),(159.598,81.10),%
(160.314,71.80),(162.853,78.00),(168.520,78.00),(170.513,74.90),(170.752,81.10),(170.936,71.80),(171.220,84.20),%
(171.708,78.00),(172.055,68.70),(173.743,74.90),(174.422,81.10),(174.604,71.80),(176.989,78.00),(178.745,74.90),%
(179.836,81.10),(183.033,78.00),(184.882,74.90),(187.223,78.00),(188.280,74.90),(189.208,81.10),(199.526,78.00)} \fill[dotblue] \p circle (1.35pt);
\draw[white,fill=black,line width=.6pt] (168.267,75) rectangle (174.267,81);
\draw[rust,line width=1.2pt] (360.68,78) circle (3pt);
\node[anchor=east] at (28,52) {LZ77};
\foreach \p in {(104.937,52.00),(107.671,48.90),(112.578,52.00),(116.600,52.00),(116.696,48.90),(116.712,55.10),(118.273,45.80),%
(123.069,52.00),(126.125,52.00),(126.284,48.90),(126.728,55.10),(126.763,45.80),(126.867,58.20),(127.555,42.70),%
(128.326,61.30),(130.177,52.00),(132.295,48.90),(133.765,52.00),(138.098,52.00),(138.141,48.90),(138.676,55.10),%
(139.980,45.80),(140.330,58.20),(140.751,42.70),(142.921,52.00),(151.286,52.00),(163.588,52.00),(176.247,52.00)} \fill[dotblue] \p circle (1.35pt);
\draw[white,fill=black,line width=.6pt] (128.123,49) rectangle (134.123,55);
\draw[rust,line width=1.2pt] (347.49,52) circle (3pt);
\node[anchor=east] at (28,26) {LZ76};
\foreach \p in {(85.353,26.00),(85.854,22.90),(85.875,29.10),(86.563,19.80),(91.841,26.00),(92.234,22.90),(92.720,29.10),%
(95.343,26.00),(97.924,22.90),(99.051,26.00),(101.664,22.90),(101.927,29.10),(101.996,19.80),(102.817,26.00),%
(106.019,26.00),(106.637,22.90),(107.036,29.10),(108.025,19.80),(109.585,26.00),(111.605,22.90),(112.019,29.10),%
(113.190,26.00),(113.952,19.80),(114.141,32.20),(115.042,22.90),(115.265,29.10),(130.003,26.00),(138.489,26.00)} \fill[dotblue] \p circle (1.35pt);
\draw[white,fill=black,line width=.6pt] (101.363,23) rectangle (107.363,29);
\draw[rust,line width=1.2pt] (332.68,26) circle (3pt);
\node[anchor=east] at (28,0) {LZW};
\foreach \p in {(39.313,0.00),(45.627,0.00),(49.729,0.00),(51.802,-3.10),(54.985,0.00),(55.074,-3.10),(55.325,3.10),%
(57.089,-6.20),(57.129,6.20),(59.821,0.00),(61.028,-3.10),(61.664,3.10),(63.102,0.00),(64.476,-3.10),%
(65.034,3.10),(65.128,-6.20),(67.950,0.00),(68.425,-3.10),(69.705,3.10),(69.852,-6.20),(71.386,0.00),%
(71.666,-3.10),(74.349,3.10),(74.599,0.00),(75.972,-3.10),(80.064,0.00),(80.366,-3.10),(102.456,0.00)} \fill[dotblue] \p circle (1.35pt);
\draw[white,fill=black,line width=.6pt] (61.754,-3) rectangle (67.754,3);
\draw[rust,line width=1.2pt] (349.64,0) circle (3pt);
\end{tikzpicture}
\caption{ASI correlations across the tRNA panel.
Each blue point represents 1,000 shuffles of one source sequence.
Vertical offsets separate nearby values.
The black square marks the mean of the 28 coefficients and the open circle marks the correlation after pooling all shuffles.}\label{genes}
\end{figure}
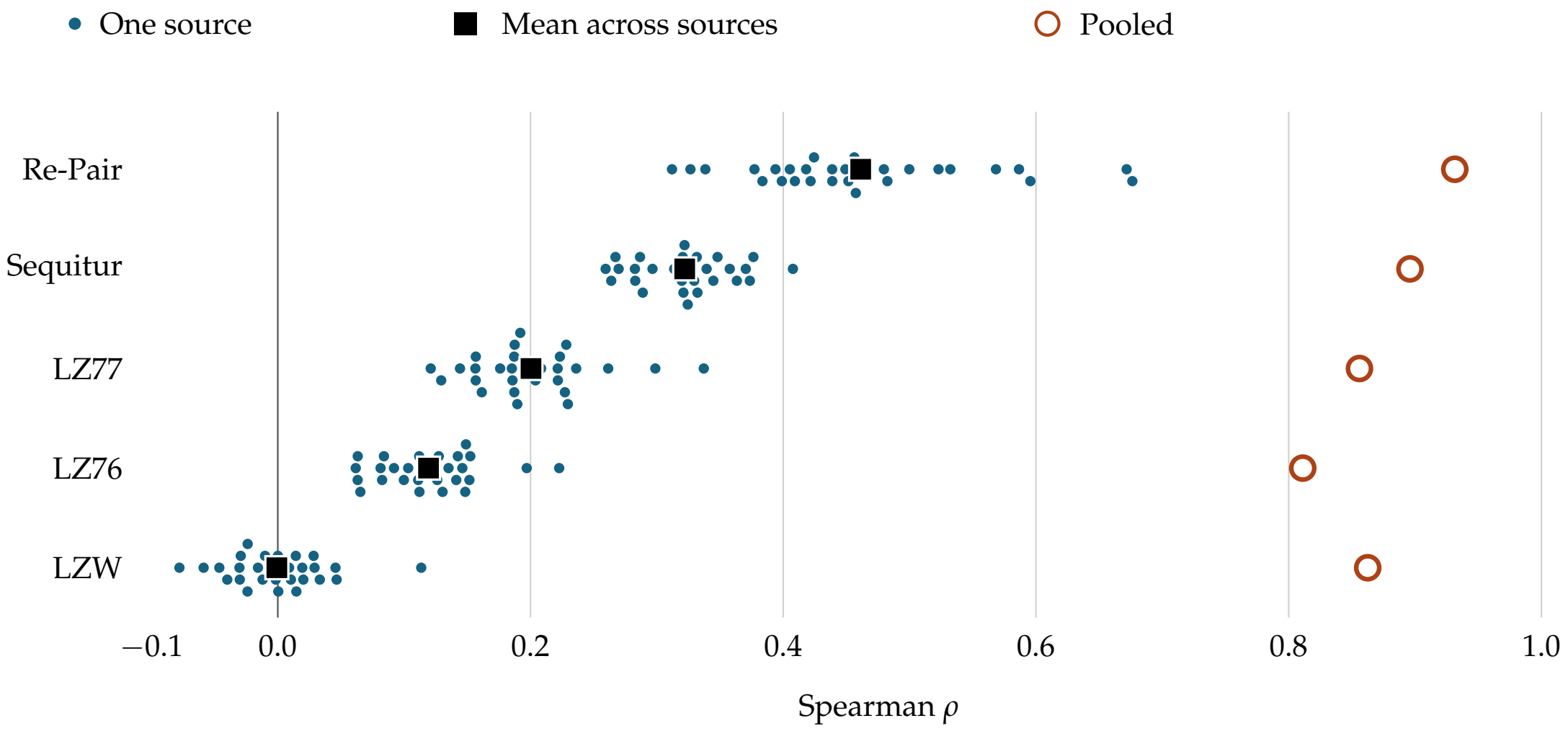

For LZW, pooling gives $\rho=0.863$.
Ranking within lengths reduces the coefficient to $0.214$.
Within sources the mean is $-0.0007$.
Fourteen coefficients are positive and fourteen negative, with $|\rho|<0.1$ in 27 of 28 groups.
The individual coefficients range from $-0.078$ to $0.114$ (Figure~\ref{genes}).
Re-Pair ranks first within every source (range $0.312$--$0.676$) and LZW last.
These results support the findings of \cite{bieniawski_assembly_2026_1}, where the three Re-Pair variants had the highest rank correlations with ASI in every fixed-length set and differences in length inflated the correlations in other sets.

We randomly permuted ASI ranks within each source 10,000 times, keeping the five measures together.
We compared the absolute mean correlation with its permutation distribution, adding one to both the exceedance count and the number of draws.
For LZW, 8,994 draws matched or exceeded the observed magnitude (unadjusted $p=0.8994$).
For each other measure the count was zero.
Table~\ref{cor} gives adjusted values.

Reading the shuffles backward keeps the same order of the five measures, with source means from $0.4521$ for Re-Pair down to $0.0166$ for LZW.
The LZW value is still small, but 200,000 draws of the same test give it an unadjusted $p=0.005$, which leaves room for a weak association.
Counting the four identical sources as one changes no forward mean by more than $0.007$.

Within a source, length and trinucleotide counts are fixed and all measures vary less.
The standard deviation falls from $3.83$ in the whole panel to $0.87$ within sources (root mean square) for ASI, from $3.18$ to $0.90$ for LZW and from $4.46$ to $1.22$ for Re-Pair.
Re-Pair keeps a mean correlation of $0.4613$ under this narrowing, so a smaller range alone does not account for the loss seen for LZW.
These results do not isolate a causal effect of composition or establish independence of ASI and LZW.

\section{Conclusions}

The repeat inventory and the measures in Table~\ref{tab1} cannot jointly determine ASI.
Even unanimous rankings can reverse the ASI order (Tables~\ref{rank} and~\ref{robust}).
In the tRNA shuffles, a strong pooled correlation with LZW nearly disappears within source sequences.
These findings are consistent with the equivalence of ASI to minimum binary grammar size.
A lossless bitstream would, of course, give the whole word back.
We ask what survives when one keeps only the numbers.

\par\vspace{12pt}
\noindent{\fontsize{12}{12}\selectfont\bfseries Abbreviations\par}
\vspace{3.8pt}
{\fontsize{9}{11.2}\selectfont\noindent
The following abbreviations are used in this manuscript:\\
\begin{tabular}{@{}ll}
ASI  & Assembly Index ($a(w)$)\\
LZ76, LZ77, LZ78 & Lempel--Ziv parsings of 1976, 1977 and 1978\\
LZW  & Lempel--Ziv--Welch\\
\end{tabular}\par}

\backnote{Supplementary Materials}{The supplement includes the binary enumeration, rank reversal data, bracketing counts, tRNA sources and shuffles, the mixed-integer model, correlation tables, permutation code, definitions of the measures and verification code.
The data presented in this study are available in the GitHub repository at
\url{https://github.com/szluk/AssemblyTheory/tree/main/Supplement} (accessed on 28 December 2026).}
\backnote{Funding}{This research received no external funding.}

\backnote{Acknowledgments}{We thank Szymon {\L}ukaszyk for his support and oversight of our research. Two large language models (LLMs), Claude Opus 5.6 (Anthropic) and GPT-6.3 Astra (OpenAI), were used for data analysis, writing code, and text editing.
The authors take full responsibility for the content of this work.
}

\backnote{Conflicts of Interest}{The authors declare no conflicts of interest.}

\label{endpage}
\end{document}